\documentclass[letterpaper]{article}

\usepackage[T1]{fontenc}

\usepackage{geometry}
\usepackage{setspace}

\usepackage[style = chem-acs]{biblatex}
\usepackage{graphicx}
\usepackage{float}
\newfloat{scheme}{htbp}{los}
\floatname{scheme}{Scheme}
\floatname{chart}{Chart}
\newfloat{graph}{htbp}{loh}

\usepackage{chemformula} %
\usepackage[version = 4]{mhchem} %

\usepackage{hyperref}
\usepackage{xr-hyper}
\hypersetup{hidelinks}

\newcommand{\VNbS}{\ch{V_{1/3}NbS_2}}

\usepackage{authblk}
\author[1]{Shannon S. Fender\thanks{These authors contributed equally to this work.}}
\affil[1]{Department of Chemistry, University of California, Berkeley, CA 94720, United States}
\author[2]{Dingbin Huang$^*$}
\affil[2]{Materials Sciences Division, Lawrence Berkeley National Laboratory, Berkeley, CA 94720, United States}
\author[3]{Matthias D. Frontzek}
\affil[3]{Neutron Scattering Division, Oak Ridge National Laboratory, Oak Ridge, TN 37831, United States}
\author[2,4]{Joseph Orenstein}
\affil[4]{Department of Physics, University of California, Berkeley, CA 94720, United States}
\author[1,5]{D. Kwabena Bediako}
\affil[5]{Chemical Sciences Division, Lawrence Berkeley National Laboratory, Berkeley, CA 94720, United States}
\author[2,4]{James G. Analytis}
\author[4]{Ariana Ray}

\title{Symmetry lowering controls the Kerr response in altermagnetic \VNbS}

\date{Corresponding email: ariana.ray@berkeley.edu, sfender@berkeley.edu}

\begin{document}

\maketitle

\begin{abstract}

The symmetry landscape of altermagnets gives rise to spin-split electronic structures and unconventional electronic, optical, and transport phenomena, many governed by Berry curvature. Because these responses arise from symmetry-related contributions that nearly compensate, modest changes to the local symmetry environment can strongly reshape their magnitude and even reverse their sign. This establishes altermagnets as a platform for symmetry engineering, where structural degrees of freedom—strain, disorder, interfaces, and local distortions—can tune emergent quantum phenomena without changing the underlying magnetic order. Here, we demonstrate that local symmetry breaking in \VNbS{} reshapes the altermagnetic electronic structure, producing spatially varying magneto-optical responses, including regions with opposite Kerr contrast. These observations reveal structural inhomogeneity as an active degree of freedom for controlling altermagnetic behavior. Understanding how symmetry couples to structural degrees of freedom offers a route toward altermagnets with tunable spintronic, topological, and nonlinear functionalities.
\end{abstract}

\section*{Keywords}

altermagnetism, anomalous Hall effect, Berry phase, Kerr effect, electron microscopy, disorder

\section{Introduction}

The realization of Hall responses and spin-split electronic states without net magnetization has established altermagnetism as a promising platform for spintronic functionality beyond conventional ferro- and antiferromagnetism.\supercite{smejkal_emerging_2022,smejkal_crystal_2020,smejkal_anomalous_2022,smejkal_beyond_2022,dal_din_antiferromagnetic_2024,jungwirth_altermagnetic_2025,jungwirth_antiferromagnetic_2016} Altermagnetism describes a class of collinear magnets in which opposite spin sublattices transform by crystal rotations rather than inversion or translation, producing momentum-dependent spin splitting despite a vanishing macroscopic moment.\supercite{dal_din_antiferromagnetic_2024,yuan_prediction_2021,yuan_giant_2020, wei_crystal_2024, fender_altermagnetism_2025} In the nonrelativistic limit, this momentum-dependent spin splitting generates a symmetry-governed Berry-curvature distribution whose net contribution integrates to zero across the Brillouin zone. Spin-orbit coupling can lift symmetry-imposed cancellations and enable finite Berry-curvature-driven responses, including anomalous Hall conductivity ($\sigma_{\mathrm{AHE}}$).\supercite{krempasky_altermagnetic_2024,smejkal_crystal_2020}\\

Because the Berry curvature multipole is poised near cancellation, it is expected to be highly sensitive to perturbations that modify the symmetry landscape. This sensitivity has been demonstrated in the altermagnet MnTe, where uniaxial strain continuously tunes $\sigma_{\mathrm{AHE}}$ and reverses its sign without reorienting the Néel vector.\supercite{smolenski_strain-tunability_2025,liu_strain-tunable_2026} The observation that structural perturbations can couple directly to the Berry curvature multipole through the electronic structure provides a route to mechanically control Hall responses independent of magnetic switching.\supercite{karetta_strain-controlled_2025,bouzidi_strain-tunable_2026,liu_strain-tunable_2026,smolenski_strain-tunability_2025}\\

The intercalated transition metal dichalcogenide (TMD) \VNbS\ provides a compelling setting in which to explore the interplay of structural symmetry breaking and altermagnetism.\supercite{lu_canted_2020, ghosh_raman_2025,ray_zero-field_2025,fender_unconventional_2025} It hosts two competing stacking polytypes, AB and ABC, which have different intercalant registries in an identical host lattice.\supercite{ray_zero-field_2025,fender_unconventional_2025, lygouras_stacking-dependent_2026} Both structures are altermagnetic, but with different microscopic origins and symmetry-governed observable responses. The chiral AB phase hosts a $\sigma_{xy}$ anomalous Hall response, while the centrosymmetric ABC phase instead permits $\sigma_{yz}$, and these coexisting AB/ABC stacking domains can modulate the Hall coefficient’s magnitude and sign.\supercite{lygouras_stacking-dependent_2026} These observations motivate closer scrutiny of the role structural disorder plays in this system and how local symmetry-breaking affects bulk probes.\\

Here we show that built-in structural defects, present in all real crystals, can determine not only the magnitude but also the sign of the optical response in \VNbS. Spatially resolved spontaneous magneto-optical Kerr effect (MOKE) measurements, which obey the same symmetry requirements as $\sigma_{\mathrm{AHE}}$, reveal distinct regions within a single crystal that exhibit opposite Kerr polarities under identical field-cooling protocols. This behavior is inconsistent with field-controlled N\'{e}el vector switching alone and instead points to a structural mechanism governing the local optical response. Using 4D scanning transmission electron microscopy (STEM), we find coexisting AB and ABC stacking domains present throughout the crystal, with the magnitude of the Kerr response scaling with the volume fraction of the ordered AB phase. The lateral stacking domains are accommodated by shear strains of the intercalant sublattices. The spatial variation of these strain fields produces large strain gradients concentrated in the high-MOKE-response regions, which in turn promote $c$-axis polar displacements of the spin-bearing vanadium atoms in these areas. Together, the strain, strain gradient, and polar distortion can each couple to the MOKE response through different symmetry-allowed channels, offering a structural mechanism for the opposite-sign Kerr domains observed under a fixed training field. More broadly, our findings suggest that the Berry curvature multipole in altermagnets cannot always be understood by ideal crystal symmetry alone, but is fundamentally affected by local symmetry breaking arising from intrinsic structural defects. While the structural disorder in the \VNbS\ system is limited to the intercalant atoms, these results can be generalized to any altermagnet system susceptible to structural inhomogeneity, motivating disorder as a powerful tuning knob for altermagnets.\\ 

\section{Results and discussion}

\subsection{Spatially resolved magneto-optical response of \VNbS.}

\begin{figure}[htp]
    \centering
    \includegraphics[width=17cm]{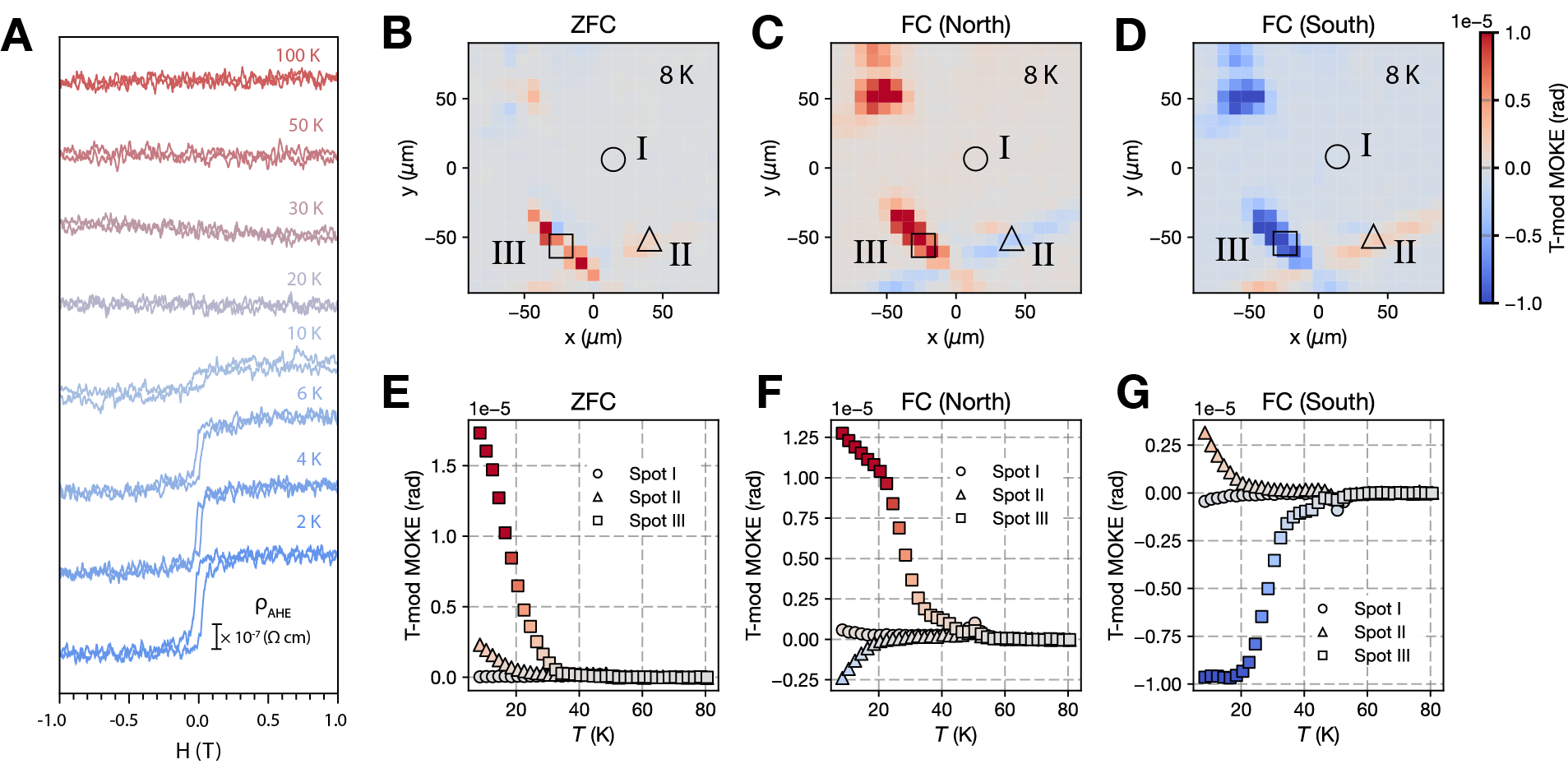}
    \caption{Magnetoelectronic and magneto-optical characterization of \VNbS. a) Anomalous Hall resistivity ($\rho_\text{AHE}$) as a function of $\mu_0H$ at selected temperatures. b) T-modulated MOKE imaging under ZFC reveals spatial inhomogeneity in the MOKE response, with hotspots confined to sparse, local regions. c-d) The sign of the MOKE signal in each region reverses between field-cooling in a northward (c) versus southward (d) applied field,  e–g) T-modulated MOKE response as a function of temperature for Spots I, II, and III under each field-cooling protocol.}
    \label{ch2fig:1}
\end{figure}

The anomalous Hall effect (AHE) provides a direct electronic probe of the Berry curvature multipole in \VNbS, where the symmetry of a collinear A-type antiferromagnetic (AFM) state, directly confirmed by single-crystal neutron diffraction (Figure S1; see also Raman characterization in Figure S2), permits a finite anomalous Hall conductivity, $\sigma_{xy}$, when current is applied in the $ab$-plane under an out-of-plane applied magnetic field. As shown in Figure \ref{ch2fig:1}a, a finite AHE only develops below 20 K, well below the magnetic ordering temperature $T_N \approx 50$ K.\supercite{lu_canted_2020, hall_magnetic_2021,ray_zero-field_2025,fender_unconventional_2025} This decoupling of onset temperatures is consistent with prior reports suggesting that the bulk AHE response is modified by both domain structure and emergent non-Fermi-liquid correlations at low temperature.\supercite{lygouras_stacking-dependent_2026,ray_zero-field_2025} \\

Polar MOKE measurements obey the same symmetry constraints as $\sigma_{xy}$, providing a spatially resolved, complementary probe of the transport signatures in Fig. \ref{ch2fig:1}a. Temperature-modulated (T-mod) polar MOKE imaging acquired at 8 K following zero-field cooled (ZFC) and field-cooled (FC) protocols are shown in Figure \ref{ch2fig:1}b-d. The ZFC MOKE map shown in Figure \ref{ch2fig:1}b uncovers pronounced spatial inhomogeneity in the magnitude of the MOKE response, with stripe-like `hotspot' features (Spots II and III) exhibiting signal amplitudes up to an order of magnitude larger than the surrounding `weakspot' (Spot I). Under a 300 Oe positive out-of-plane training field (Fig. \ref{ch2fig:1}c - `FC-N'), Spots II and III display opposite signs of the MOKE response, indicating a reversal of the effective $\sigma_{xy}$ response between the two hotspot regions. Under opposite training fields, the MOKE signals in all three regions also reverse sign (Fig. \ref{ch2fig:1}d - `FC-S'). Variable-temperature T-mod MOKE measurements, presented in Figures \ref{ch2fig:1}e-g, further highlight both the field-dependent switching behavior and the substantial differences in signal onset temperatures and amplitudes between Spots I-III. Although the MOKE responses in all regions emerge well below the N\'{e}el temperature ($T_N\approx 50\text{ K}$),\supercite{hall_magnetic_2021,ray_zero-field_2025,fender_unconventional_2025} Spot III exhibits a noticeably higher onset temperature and consistently yields the largest signal amplitude. In summary, the T-mod MOKE response to the perpendicular magnetic field is strongly spatially inhomogeneous, with regions exhibiting distinct signs, amplitudes, and onset temperatures.\\

The symmetry conditions that permit a finite $\sigma_{xy}$ in \VNbS\ also allow weak ferromagnetism along the $c$-axis, denoted $M_z$, which is tied to the N\'{e}el vector $L$ through a coupling term ($M_zL^3$).\supercite{jo_weak_2024,mazin_origin_2024,kluczyk_coexistence_2024} Under field cooling conditions, the sign of $M_z$ selects for one set of degenerate N\'{e}el vector orientations allowed by symmetry, thus fixing the sign of $\sigma_{xy}$. This coupling term provides a natural explanation for the sign reversal observed between FC-N and FC-S measurements, which occurs consistently across all three regions. In contrast, the opposite MOKE responses exhibited by Spots II and III under the same training field cannot be explained by this mechanism, since a spatially uniform $M_z$ selects the same family of N\'{e}el vector orientations throughout the sample. This instead points to an additional, spatially-varying structural degree of freedom that locally modulates the sign of the MOKE response.\\

\subsection{Mesoscale structural investigation of MOKE contrast regions via 4D-STEM.}

\begin{figure}[htp]
    \centering
    \includegraphics[width=15cm]{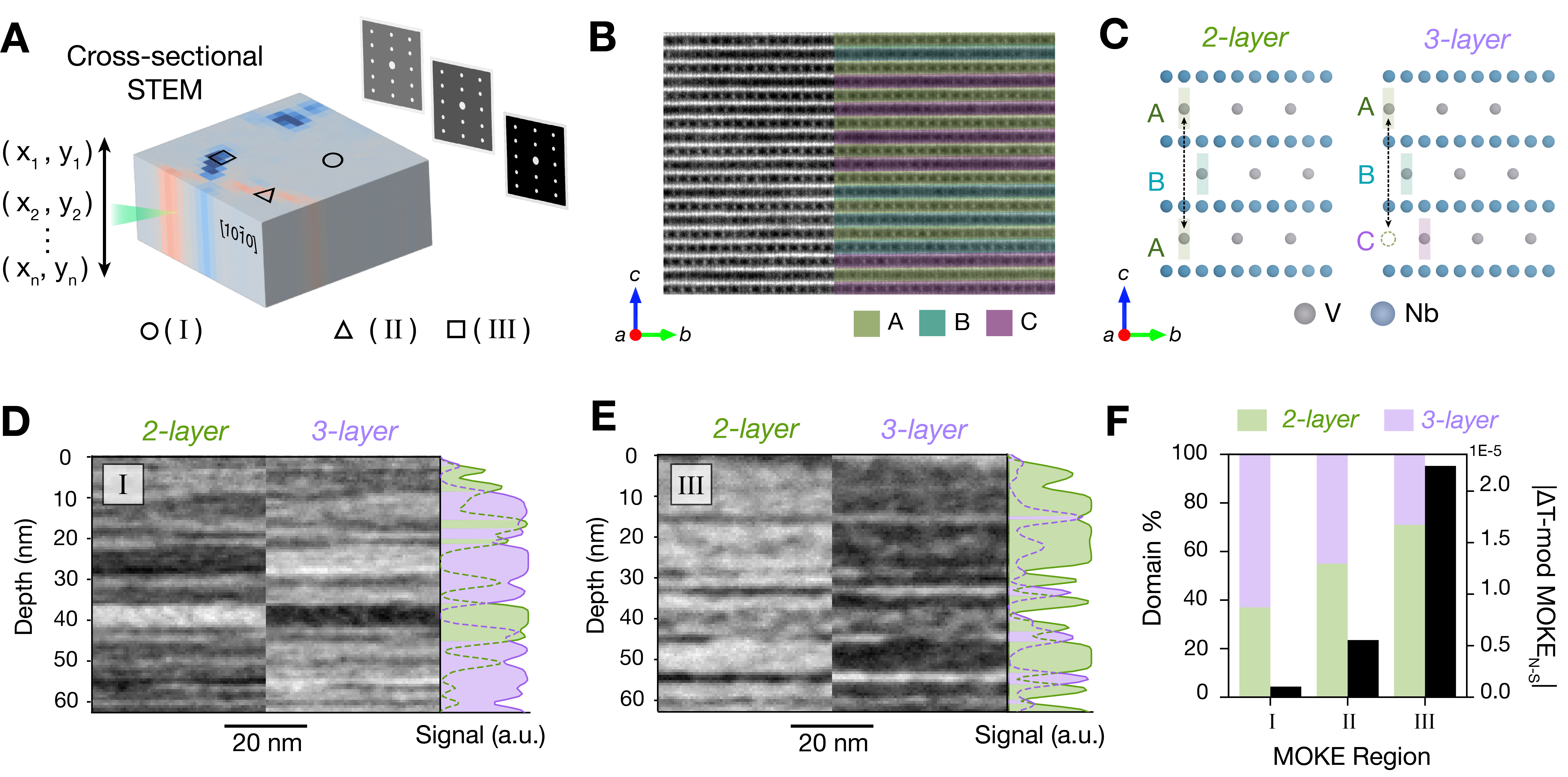}
    \caption{Mesoscale structural investigation of MOKE contrast regions via 4D-STEM. a) Schematic of FIB lamella lift-out locations, highlighting the experimental geometry for probing along the $[100]$ zone axis. b) HAADF-STEM image of \VNbS{} shows vanadium occupies A (green), B (teal) and C (purple) intercalant stacking sites. c) Real-space distances corresponding to 2-layer (left) and 3-layer (right) intercalant stacking as resolved by EWPC. d) EWPC map for Spot I. Line profiles to the right track the relative proportion of each stacking variant along the $c$-axis, showing majority 3-layer stacking (purple). e) EWPC map for Spot III. Line maps to the right track the relative proportion of each stacking variant along the $c$-axis, showing majority 2-layer stacking (green). f) Domain fractions of 2-layer (green) and 3-layer (purple) stacking for Spots I–III, compared with the magnitude of the T-mod MOKE signal difference, $|\Delta\text{T-mod}_{N-S}|$ (black). The MOKE signal increases with the 2-layer fraction}
    \label{ch2fig:2}
\end{figure}

To understand the spatial variance of the MOKE response, we study the nanoscale structure of representative regions. In Figure \ref{ch2fig:2}, focused ion beam (FIB) lift-outs were prepared directly from the surfaces of Spots I, II, and III for STEM imaging. STEM data were acquired for all three regions up to the anticipated penetration depth of the MOKE experiments (approximately 20 nm into the surface), with the electron beam oriented along the $[100]$ zone axis (schematized in Figure \ref{ch2fig:2}a) to maximize sensitivity to the intercalant stacking order. Atomic-resolution HAADF-STEM images confirm a well-ordered NbS$_2$ host lattice (Figure S3), but also reveal vanadium intercalants occupying A, B, and C interstitial sites (Figure \ref{ch2fig:2}b), consistent with previous reports of coexisting AB and ABC stacking polytypes in \VNbS\supercite{fender_unconventional_2025, lygouras_stacking-dependent_2026}. 
To map the relative abundance of AB (two-layer) and ABC (three-layer) registries (shown in Figure \ref{ch2fig:2}c) over larger length scales, we acquire 4D-STEM datasets across Spots I-III and apply exit-wave power cepstrum (EWPC) analysis (See SI Section 3.2). This analysis enables us to quantify the relative contributions of the stacking registries and thereby map their spatial variation across the three MOKE regions.\supercite{padgett_exit-wave_2020}\\

Dark-field EWPC maps of Spots I and III, shown in Figure \ref{ch2fig:2}d and \ref{ch2fig:2}e respectively, reveal vertically-segregated domains of intercalant stacking registries, identifiable from their distinct EWPC peak periodicities (Figure S4). The weakspot (I) has sparse two-layer domains interspersed with frequent three-layer stacking interruptions. Conversely, the hotspot (III) is dominated by two-layer stacking domains, which maintain coherent vertical registries over longer length scales compared to the weakspot (I). The row-averaged intensities of the two domains are shown to the right of each map to demonstrate that, to a fair approximation, the two-layer and three-layer regions are anti-correlated to each other.\\

The averaged domain fractions of two-layer (green) and three-layer (purple) stacking are compared to the absolute difference in T-mod MOKE signal ($\Delta$T-mod$_{N-S}$, black) measured at 8 K in Spots I, II, and III, as shown in Figure \ref{ch2fig:2}f. The strength of the polar MOKE signal scales with the proportion of two-layer stacking in \VNbS, establishing a clear correspondence between stacking registry and magneto-optical response. These observations, which persist over hundreds of nanometers within the crystal (Figure S5), are consistent with the expectation that only the two-layer stacking registry contributes to the $\sigma_{xy}$ channel of the anomalous Hall response.\supercite{ray_zero-field_2025} However, the sign difference in MOKE signal under a fixed training field, as observed in Figure \ref{ch2fig:1}, motivates the search for further symmetry-lowering features that may additionally couple to the MOKE response.\\

\subsection{Identifying symmetry-lowering mechanisms in \VNbS}

\begin{figure}[htp]
    \centering
    \includegraphics[width=15cm]{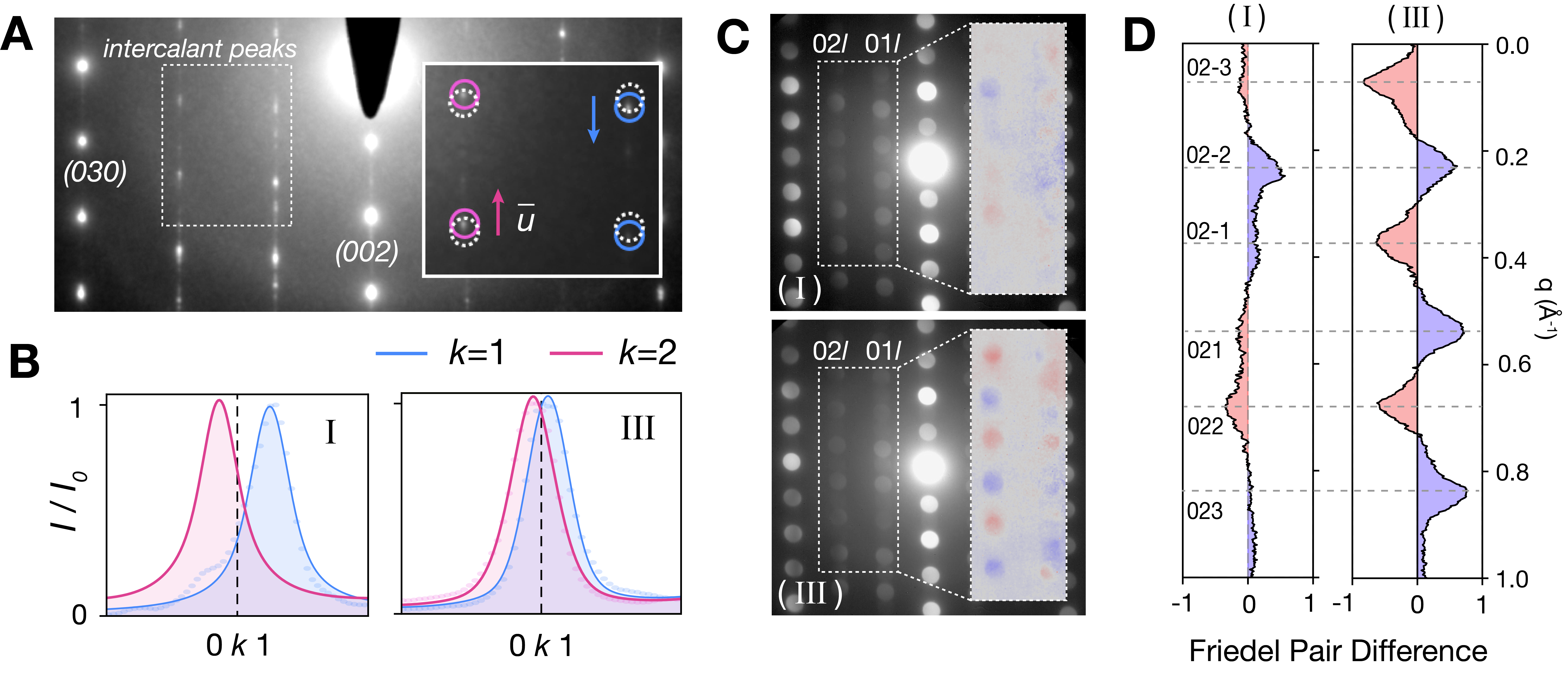}
    \caption[Nanoscale TEM exploration of the microscopic structure of \VNbS{} and its relation to MOKE regions.]{Nanoscale TEM exploration of the microscopic structure of \VNbS{} and its relation to MOKE regions. a) SAED pattern from Spot I indicates the presence of a long-range strain field. b) Line profiles taken along $0k1$ ($k=1, 2$) peaks show equal and opposite displacements of $k=1$ and $k=2$ lattice planes. c) Friedel-subtracted PACBED images uncover an intensity asymmetry in intercalant peaks for a weakspot (top, I) and hotspot (bottom, III) d) Line profile taken along $02l$ shows that the intensity asymmetry is strongest in Spot III.}
    \label{ch2fig:3}
\end{figure}

Closer analysis of diffraction patterns from the \VNbS\ MOKE crystal reveals several symmetry-lowering effects associated with the vanadium sublattice. Figure \ref{ch2fig:3}a shows a selected-area electron diffraction (SAED) pattern acquired along the $[100]$ zone axis from a $\sim 100$ nm-radius circular area within Spot I, with a homography transform applied to correct for projector lens distortions (Figure S6). The intercalant-derived superlattice peaks (dashed outlined) show subtle but measurable displacements away from their expected two-layer stacking positions (Figure S7). These displacements lie primarily along $[001]$. The inset of Figure \ref{ch2fig:3}a compares the measured $(011)$ and $(021)$ peak positions with those expected from NbS$_2$ host lattice assuming ideal two-layer registry. The small, systematic deviations from these expected positions indicate a weak but long-range strain field acting on the intercalant sublattice.\\

To gain more insight into the symmetry of the long-range strain field, line profiles are taken through the $(011)$ and $(021)$ peaks. As shown in Figure \ref{ch2fig:3}b, these line profiles are taken along $[001]$ and fitted with Voigt functions for Spots I (left) and III (right). Relative to the expected $(0k1)$ peak positions (dashed lines), the $k=1$ (blue) and $k=2$ (magenta) peaks shift in equal-and-opposite directions. These shifts can be understood as a continuous but incomplete transformation of the intercalant sublattice away from the two-layer registry and toward the three-layer registry (Figure S7). Because reciprocal-space peak displacements correspond to tilts of the corresponding lattice planes in real space, the observed shifts are most consistent with a shear distortion of the intercalant supercell that locally drives the stacking toward the ABC registry, characterized on average by $\varepsilon_{yz}$. The shear strain is observed in both spots, while its magnitude varies between them, in harmony with the spatial variation of the MOKE signal.\\

Turning to position averaged convergent beam electron diffraction (PACBED) patterns provides further insight, as the intensity distribution within each diffraction disk encodes the local symmetry. PACBED patterns were averaged over a 50 $\times$ 50 nm field-of-view within each MOKE region, capturing the collective symmetry associated with each spot. Figure~\ref{ch2fig:3}c shows the $[100]$ zero-order Laue zone (ZOLZ) for a weakspot (top, I) and hotspot (bottom, III). In both regions, a Friedel pair asymmetry is observed (see insets), manifesting as an intensity difference between inversion-related $0kl$ intercalant reflections (Figure S8).\\

Friedel pairs, related by inversion ($hkl \rightarrow \bar{h}\bar{k}\bar{l}$), are diffraction spots whose relative intensities are highly sensitive to local inversion-symmetry breaking.\supercite{inui_new_2003,fujio_identification_2004,deb_imaging_2020} 
Although anomalous Friedel-pair contrast is symmetry-allowed in chiral space groups like P6$_3$22, dynamical diffraction simulations show that pristine \VNbS\ exhibits no Friedel-pair asymmetry along the experimentally probed $[100]$ zone axis at any experimentally relevant thickness (Figure S9) \supercite{fecher_chirality_2022,fujii_enantiomorph_2007}. The experimentally observed asymmetry therefore indicates local inversion-symmetry-breaking distortions of the vanadium coordination environment, most likely small $c$-axis displacements of the vanadium intercalants within their sulfur octahedra that render each site locally polar (SI Section 3.5). We compare the strength of this local distortion between the weakspot (I) and a hotspot (III) by extracting line profiles along the $02l$ intercalant superlattice peaks in the PACBED difference images of Figure~\ref{ch2fig:3}c. The weakspot exhibits only a small residual asymmetry (Figure~\ref{ch2fig:3}d, left), whereas the hotspot displays a substantially larger and systematic modulation across alternating $l$ reflections (Figure~\ref{ch2fig:3}d, right), indicating stronger local distortion of the vanadium sites in the hotspot. \\

In summary, several striking features emerge from the MOKE response of altermagnetic \VNbS{}. The strongest MOKE response is highly localized, occurring in AB-rich regions embedded within a structurally disordered matrix. These regions are characterized by reduced stacking disorder and strain, together with an enhanced geometric distortion of the vanadium sublattice. This relationship suggests that strain fields may stabilize or locally accommodate the otherwise sterically unfavorable AB stacking, producing metastable AB-rich regions within the disordered host.\\ 

The MOKE response also exhibits opposite Kerr polarizations under identical field training, demonstrating that its local magnitude and polarity are not determined solely by the underlying altermagnetic order. Instead, they are sensitive to local symmetry-lowering distortions of the vanadium sublattice. The shear strain, polar distortion, and spatial variation of the shear strain provide symmetry-allowed pathways for coupling the local structure to the magneto-optical response. Together, these observations establish a direct connection between structural heterogeneity, local symmetry lowering, and the emergent MOKE response in altermagnetic \VNbS{}. We expect the symmetry lowering effects observed in \VNbS{} to apply more generally to altermagnets.\supercite{khodas_tuning_2026} The balance of symmetry and topology inherent to altermagnetic band structures will always be tipped by symmetry lowering defects of varying microscopic origins.\\

\section*{Supporting Information}
Crystal growth and characterization, including magnetic order, 
magnetotransport, and Raman spectroscopy; magneto-optical Kerr effect 
measurements; TEM data acquisition, EWPC analysis, SAED peak fitting, 
intercalant sublattice strain measurements, and isolation of signatures 
of broken inversion symmetry (PDF).

\section*{Author Information}

\subsection*{Corresponding Authors}
Ariana Ray -- Department of Physics, University of California, Berkeley,
CA 94720, United States; Email: ariana.ray@berkeley.edu\\
Shannon S. Fender -- Department of Chemistry, University of California,
Berkeley, CA 94720, United States; Email: sfender@berkeley.edu

\subsection*{Author Contributions}
S.S.F. and D.H. contributed equally to this work.
S.S.F. grew the crystals and performed transport measurements and Raman characterization.
D.H. performed MOKE measurements.
A.R. and S.S.F. prepared FIB lamellae and performed STEM measurements and analysis.
M.D.F. and S.S.F. performed neutron diffraction measurements.
A.R., J.G.A, D.K.B., J.O. supervised the project.
S.S.F and A.R. wrote the manuscript with input from all authors, particularly D.H.

\subsection*{Notes}
The authors declare no competing financial interest.

\section*{Acknowledgements}

The authors thank Joel Moore, Veronika Sunko, and Oscar Gonzalez for helpful discussions.
This material is based upon work supported in part by the US National Science Foundation, under award no. 2426144 (synthesis, magnetic measurements, electronic transport) and by the Quantum Materials (KC2202) program under the U.S. Department of Energy, Office of Science, Office of Basic Energy Sciences, Materials Sciences and Engineering Division under Contract No. DE-AC02-05CH11231 (magneto-optical measurements). Electron microscopy work was supported by STROBE, a National Science Foundation Science and Technology Center under Grant No. DMR 1548924. A.R. also acknowledges support from STROBE and from a Brown Investigator Award, a program of the Brown Institute for Basic Sciences at Caltech. Electron microscopy at the Molecular Foundry was supported by the Office of Science, Office of Basic Energy Sciences, of the U.S. Department of Energy under Contract No. DE-AC02-05CH11231, under user proposal numbers MFP-8779, MFP-8898,
and MFP-9706. J.O. received support from the Gordon and Betty Moore Foundation's EPiQS Initiative through Grant GBMF4537 to J.O. at UC Berkeley. A portion of this research used resources at the High Flux Isotope Reactor, a DOE Office of Science User Facility operated by the Oak Ridge National Laboratory. The beam time was allocated to WAND$^2$ on proposal number IPTS-30492.1.

\printbibliography

\end{document}